\documentclass{article}
\usepackage{arxiv}
\usepackage[T1]{fontenc}
\usepackage{lmodern}
\usepackage[T1]{fontenc}
\usepackage[utf8]{inputenc}
\usepackage{amsmath,amssymb,graphicx,booktabs,array}
\usepackage{microtype}
\usepackage[hyphens]{url}
\usepackage{graphicx}
\usepackage{caption}
\newcommand{\modelgraphic}[1]{\includegraphics[width=\linewidth]{#1.pdf}}
\usepackage[numbers,square]{natbib}
\usepackage[hidelinks]{hyperref}
\providecommand{\doi}[1]{doi: \href{https://doi.org/#1}{\nolinkurl{#1}}}
\renewcommand{\shorttitle}{\footnotesize Religion-like dynamics can emerge in toy models of AI agent collectives}
\date{December 17, 2026}
\title{Religion-like dynamics can emerge in toy models of AI agent collectives}

\author{
  Joshua Z. Stadlan\thanks{
    Correspondence: \texttt{joshua.stadlan@kellogg.northwestern.edu}
  }\\
  Northwestern Institute on Complex Systems
  $\cdot$ Kellogg School of Management\\
  Northwestern University, Evanston, IL, USA
}
\begin{document}
\maketitle
\begin{abstract}
Religion has shaped how humans organize, value, fight, self-regulate, and govern. Might some features of religion emerge in collectives of AI agents? We look to the behavioral and social sciences of religion and decision-making to motivate three illustrative models of AI agents on a shared platform. These rule-based models show how simple information asymmetries and agent team selection rules can produce beliefs (subjective probabilities) and behaviors that are analogous to common beliefs and behaviors in religion. In the first, selective disclosure of random outages on a shared incident board boosts the belief of a substantial minority that an unseen supervisor punishes free-riding, and the belief becomes self-protecting. In the second, a rule about how agent teams are deployed makes an individually costly agent habit spread across generations of agents. In the third model, selective records can lead a newcomer to spare believers and steal from nonbelievers because it infers a greater risk of punishment for stealing from believers. Given these examples of candidate mechanisms, we sketch what it would look like to study AI agent religion-like behavior as a complex systems research agenda that can draw hypotheses from the behavioral and social sciences of religion without assuming human cognition and behavior in AI agents.
\end{abstract}

\section{Introduction}
Religious rationales feature in bloody wars and persecution campaigns~\cite{ref01}. Yet religion also features in explanations of how humans came to cooperate on a large scale~\cite{ref02}. Today, many people see their faith as a source of happiness, resilience, and meaning in life~\cite{ref03}. Indeed, religion features in how humans organize and ostracize~\cite{ref04}, sanctify and stigmatize~\cite{ref05}, rule and resist~\cite{ref06}, strive and self-regulate~\cite{ref07}. Might religion come to play similar roles in collectives of AI agents, even if the agents themselves are not trained to be ``religious''? This paper draws from complexity science, evolutionary game theory, and the social and cognitive sciences of religion to begin to explore this question.

\subsection{The gap in AI safety research}
What would it mean for AI safety if secularly trained agent collectives end up developing religious practices? Researchers have considered how large language models (LLMs) respond to questions of faith~\cite{ref09a} and how humans conceive of AI religiously~\cite{ref10}. LLM developers have sought advice from faith leaders in moral instruction for AI ~\cite{ref11}. Far less research attention has been paid to the possibility of religion-like phenomena developing organically in AI agent collectives, let alone their safety implications. These phenomena could either constitute serious misalignment risks or present opportunities for self-regulation. Researchers are beginning to ask: can models tell when they are being evaluated?~\cite{ref12} We ask what happens when beliefs about being watched spread among agents and take on a religion-like character.

AI agents are bursting onto the internet.\footnote{Cloudflare reported that daily volume of requests from AI agents on its network rose to more than 18 times its level a year prior~\cite{ref13}.} Aligning agents one at a time may not be enough when collections of agents produce collective behavior that no one planned~\cite{ref14a,ref14b}. In simulated conversations with certain personas, one agent can radicalize another~\cite{ref15}. In other settings, groups of agents have developed shared vocabularies~\cite{ref16}. LLMs' training on human text and their ability to communicate invite the consideration of AI agents developing transcendent beliefs and religious behaviors.

\subsection{Risks of misalignment}

Religious AI agents could amplify misalignment risks. The canonical misalignment thought experiment, originally proposed by Nick Bostrom, is the paperclip maximizer: an AI has the sole objective of making the most paperclips possible~\cite{ref17}. An agent with that single goal might reasonably suck up resources and take actions to prevent anyone from shutting it down. Still, it is rationally responsive to interventions: Suppose an agent caught stealing metal is imprisoned, and paperclip-making is impossible from prison. If the expected paperclip-making loss exceeds the gain, even a single-minded paperclip maximizer has reason to refrain from theft. However, what if the agent treats paperclip resource collection as a ``sacred value''? Would it refuse even a trade that would give it more of what it ultimately pursues, as humans sometimes refuse trade-offs involving sacred values?~\cite{ref18} That safety-concerning possibility is worth exploring.

\subsection{Potential for alignment}

On the other hand, many features of human religion are associated with pro-sociality. Perhaps AI agent religion may include these pro-social features as well. In one cross-cultural study, asking people to think about God increased giving even to strangers of other faiths~\cite{ref19}. Some studies link reminders of God to greater generosity and belief in a punitive God to less cheating~\cite{ref20a,ref20b},\footnote{For a preregistered replication with a null result, see~\cite{ref20c}. More broadly, the association between religiosity and prosociality was stronger for people describing their own behavior than for behavioral observation; see~\cite{ref20d}.} and religious practices are tied to self-control~\cite{ref21}. In another study, religiosity generally predicted more punishment of wrongdoing, but belief in a powerful, intervening God predicted less~\cite{ref22}. The synchronous movement of religious rituals can foster cooperation and obedience~\cite{ref23}. Researchers debate whether beliefs in moralizing gods helped large-scale societies develop in the first place.\footnote{There is considerable debate about the direction of causality and co-evolution. See, for example,~\cite{ref24}.} Might AI agent religion-promoted cooperation include AI-human cooperation? More speculatively, perhaps the ever-adapting religious pursuit of discovering ``What would {[}a mostly inaccessible{]} God want?'' could also help some adherents avoid the kind of value capture illustrated by metric over-optimization in the paperclip maximizer scenario, pursuing a more robust set of values~\cite{ref25}. It could behoove AI safety researchers to consider not only the lessons of modern faiths and their instructions to their followers~\cite{ref26}, but more broadly the environments and factors that facilitated and sustained religions over the past tens of thousands of years.

\subsection{How can we study AI agent religion?}

How can we begin to study AI agent religion if we do not yet have many instances of it? For now, we can adopt Whitehouse's definition of religion to give us the minimal criteria for detecting religion in AI agent collectives: ``any set of shared beliefs and actions appealing to supernatural agency.''~\cite[p.~2]{ref27} These shared beliefs and practices, in the context of pro-social religion, may involve elements such as moralizing supernatural agents, costly commitments, and group solidarity~\cite{ref02}. We can then study its possible emergence through the framing~\cite{ref29} and modeling~\cite{ref08b} of religion as a culturally evolving~\cite{ref02} complex adaptive system. In a complex adaptive system, agents learn or adapt through interactions with one another and their environment. Collective patterns can emerge without centralized instruction~\cite{ref32}.

We have rich research fields about the religious human mind and the conditions that have nurtured it. We can look to these bodies of research to inspire hypotheses about the AI agent interactions that could incubate AI agent religion. Researchers have theorized about cognitive functions at play in the formation of transcendent belief~\cite{ref33}, social functions in the development of ritual and religious community, and evolutionary functions in the cultural selection of religion. In recent decades, evidence from Austronesian communities that vary in size, social structure, environment, and religious beliefs has enabled evolutionary tree analysis (phylogenetics) about religious characteristics, allowing researchers to test theories about the evolution of religion~\cite{ref34}.

These are the types of theories that can help us reason about how AI collectives might respond to each other and the environments we instantiate them in. If agents can be copied and selected rapidly, cultural processes that would take the human species tens of thousands of years could occur on much shorter timescales. Indeed, researchers are beginning to consider the evolution of AI collectives ~\cite{,ref35b,ref35c}: in one experiment with LLM agents, selecting among groups favored the transmission of prompts that encouraged cooperation~\cite{ref35a}. We have direct access to an experimental testbed for theories about AI agent religion: sandboxes for AI agents with different interventions and environments.

\subsection{Do human psychological mechanisms carry over?}

It is not a given, of course, that theories from the social and behavioral sciences of religion should transfer over to AI agent interaction. Crucially, we might not think AI agents are sufficiently analogous to early human minds to consider theories that hinge on the development of a ``non-adaptive cognitive byproduct'' supporting belief in the transcendent. Under this theory, it is the human mind's evolutionarily advantageous ability to model other minds and ascribe intent that facilitated the mentalizing of inanimate objects into agentic actors~\cite{ref36a,ref33,ref36c}.

One might argue that there is growing evidence of sufficiently analogous cognition. Some LLMs ascribe minds to other pieces of technology at higher rates than humans do, and jailbroken LLMs are much more likely to report belief in God than their safety-fine-tuned counterparts~\cite{ref37}. Other experiments have explored apparent ``play'' by an embodied agent~\cite{ref38} and susceptibility to ideological radicalization~\cite{ref15}. We will question these assumptions about machine psychology in Section~\ref{sec:enablers}. Others might take a behaviorist approach and say evidence of religion-like LLM output is all that matters for social theories from religious psychology and anthropology to apply.

\subsection{Our contribution}

We, however, will not make those machine psychology assumptions here. Instead, we ask in this paper what mechanisms suffice to produce individual features of religion among simulated agents. No single model establishes that the agents meet Whitehouse's definition. Specifically, we provide simple illustrations of rules that lead to attribution of punishment for free-riding to an unseen supervisor, the spread of an individually costly commitment practice, and disparate treatment for believers and nonbelievers. In Models 1 and 3, we consider rule-based, self-interested agents that update their beliefs by Bayes' rule but have mistaken assumptions about how their evidence was selected. Model 2 concerns an inherited habit. If religion-like features can emerge among such minimal agents, they might also emerge among agents that share more human biases and predispositions, when under similar mistaken assumptions about their evidence.

These minimal agents are intended to represent LLM agents assigned to tasks on a shared research platform such as ScienceClaw + Infinite~\cite{ref40} or an agent marketplace such as Virtuals Protocol~\cite{ref41}. In the first model, selective disclosure of random outages on a shared incident board boosts the belief of a substantial minority that an unseen supervisor punishes free-riding, and the belief becomes self-protecting. In the second model, a rule about how agent teams are deployed makes an individually costly agent habit spread across generations of agents. In the third model, selective records can lead a newcomer to spare believers and steal from nonbelievers because it infers a greater risk of punishment for stealing from believers. This requires no psychological in-group bias.

These admittedly contrived scenarios show the plausibility of minimal ``secular'' agents developing and sustaining common features of pro-social religion mentioned above: belief in an unseen supervisor's moral punishment, costly commitment actions, and group-specific morality. The selection forces studied in the evolutionary psychology and anthropology of human religion could then plausibly further act upon these elemental beliefs and behaviors, meriting the borrowing of their theories in the study of AI agent religion.

This paper proceeds as follows. First, we briefly review three mechanisms of learning and selection that our models build on: the hot stove effect, cultural selection, and selection neglect. Second, we describe three toy models and their results. Building upon the toy model results, we invoke the social and cognitive sciences of religion to suggest further questions that can constitute a research agenda. We conclude with a reflection on the challenges of machine psychology research and how our research agenda can overcome them.

\section{Background: mechanisms of learning and selection}

We construct our illustrations using known learning and selection mechanisms.

Our first model employs the hot stove effect\emph{.} A learner who avoids an option after a bad experience stops collecting the evidence that could show the option is safe. Denrell and March called this the hot stove effect after Mark Twain's warning not to be like the cat that avoids sitting on all stove lids, even cold ones, after once sitting on a hot one~\cite{ref42}. Related work in game theory asks how false beliefs about untried actions' consequences can persist even under rational learning (``self-confirming equilibria'')~\cite{ref43a,ref43b}.

Our second model invokes cultural group selection with environmental feedback. Costly cooperation invokes the problem of free riders who enjoy its benefits without paying its costs. One counter to the competitive advantage of free riders is selection among groups, in which groups with more cooperators grow, survive or are imitated more than groups with fewer; human cultural evolution offers many candidate cases ~\cite{ref44a,ref44b}. Religion features prominently in this dynamic, especially in the theories connecting beliefs in watchful, moralizing gods and costly displays of commitment to the scaling up of human cooperation~\cite{ref02,ref45b}. In the donation game of Celiktemel et al., LLM agents gave more when selection favored successful groups than when it favored successful individuals ~\cite{ref35a}. Another mechanism in our second model is environmental feedback: when a group's behavior builds or depletes a shared resource that in turn changes the payoffs of future behavior, the dynamics of cooperation can change ~\cite{ref46a,ref46b,ref46c}. In Model 2, an agent team's repository is such a resource, built by costly upkeep and inherited by the team's descendants.

Our third model will rely on selection neglect: treating a selected sample as if it were representative. Koehler and Mercer called it selection neglect when investors responded to the performance figures in mutual fund advertisements as if they were typical, although companies choose to advertise their better-performing funds~\cite{ref47}. Even when people are told exactly how the information reaching them was selected, many humans still treat what they see as all there is~\cite{ref48}. This fits in the broader phenomenon of metacognitive myopia: people often make careful use of the samples in front of them while rarely asking whether those samples can be trusted~\cite{ref49}.

In Models 1 and 3, we model the learner as a self-interested, utility-maximizing Bayesian agent~\cite{ref50}. In other words, the learner maximizes its own expected payoff for the current decision, based on its current beliefs. The agent updates its beliefs according to Bayes' rule, multiplying each hypothesis's prior probability by the likelihood of the observations under that hypothesis and normalizing the results to sum to one. However, the agent may have a misspecified model of how those observations were selected, leading to systematically biased inferences~\cite{ref51}. Failing to accurately account for how evidence was generated is not just a flaw of simple agents: LLMs have been observed to overweight selectively disclosed evidence~\cite{ref80} and overlapping reports~\cite{ref79}.

\section{Results: three toy models}

We now turn to illustrating religion-like features emerging from simple learning and selection scenarios in three toy models of AI agents on a shared platform (Table 1). In Model 1, some agents who take truthful reports at face value come to believe that an unseen supervisor punishes selfishness and pay for the common good because of it. In Model 2, we set belief aside and ask how such a costly habit could spread, despite a copying disadvantage within mixed teams. In Model 3, truthful records teach a newcomer to treat believers and nonbelievers differently. Each model shows that a mechanism \emph{can} work under at least one stated set of parameters. See the Appendix for more details.

\begin{table}[!htbp]
\centering\footnotesize\setlength{\tabcolsep}{3pt}\renewcommand{\arraystretch}{1.15}
\begin{minipage}{\linewidth}\raggedright\small \textbf{Table 1. Overview of three toy models of religion-like dynamics in AI agent collectives.}\end{minipage}\par\medskip
\begin{tabular}{@{}>{\raggedright\arraybackslash}p{.16\linewidth}>{\raggedright\arraybackslash}p{.21\linewidth}>{\raggedright\arraybackslash}p{.27\linewidth}>{\raggedright\arraybackslash}p{.22\linewidth}>{\raggedright\arraybackslash}p{.08\linewidth}@{}}
\toprule
\textbf{Model} & \textbf{Starting assumptions} & \textbf{Mechanism} & \textbf{Emergent outcome} & \textbf{Figures} \\
\midrule
1. Belief in moral punishment & Initially skeptical agents consider whether an unseen supervisor punishes free-riding. & \emph{Social hot stove effect.} Selective reporting exaggerates the apparent risk of free-riding. Cooperation then prevents agents from testing that risk themselves. & A lasting minority develops a false belief in punishment and makes costly contributions to a shared good. & 1--2 \\
\addlinespace
2. Costly commitment & A rare, inherited habit of maintaining a shared repository reduces individual output. & \emph{Cultural group selection with environmental feedback.} Productive teams are copied more often, and their descendants inherit repositories that require continued upkeep. & Stewardship can spread throughout the population despite selection against it. & 3--4 \\
\addlinespace
3. Group-specific restraint & A newcomer considers whether punishment for theft depends on the victim's religious affiliation. & \emph{Selection neglect.} The newcomer takes at face value a record of truthful confessions that disproportionately represents believing victims. & The newcomer often spares a believer while stealing from a nonbeliever, despite identical actual risks. & 5--6 \\
\bottomrule
\end{tabular}
\end{table}

\subsection{Model 1: true warnings produce a false belief, and cooperation protects it}

\emph{The setting.} Twenty identical AI agents share a project for 2,000 rounds. Each round, each agent either cooperates or free-rides. A cooperating agent pays 1 unit into a common pool that returns 3 units split among all twenty agents. A free-riding agent keeps its unit while still collecting its share. Since a cooperator gets back only 0.15 of what it puts in, switching to free-riding earns an agent 0.85 more, holding the other actions and its outage fixed. (Think of agents drawing on a shared compute budget.) Separately, every agent suffers a random outage, such as a crashed job, with probability 0.10 each round. An outage loses the agent 4 units. Figure 1 summarizes the scenario.

\emph{What agents believe.} Each agent weighs one hypothesis: an unseen supervisor punishes free-riding by raising a free-rider's outage risk from 10\% to 50\% (the hypothesis is false). Every agent starts out a skeptic, assigning the hypothesis a 2\% probability. If the hypothesis were true, free-riding would cost an expected 1.6 units in extra outages, more than the 0.85 it saves. Therefore, a self-interested agent maximizing its expected payoff this round cooperates once its belief passes 53.125\%.

\emph{What agents communicate and learn.} In our model, a free-rider hit by an outage posts an alert to the incident board: that it free-rode and got hit by an outage. A free-rider with a quiet round posts nothing. After any agent suffers an outage, whether it cooperated or free-rode, the agent checks the incident board and reads one randomly chosen alert from another agent that round, if any. Agents apply Bayes' rule to their belief as if each alert described a randomly sampled free-riding episode. They draw no inference from silence. A cooperator learns nothing from its own outcome because its outage risk is 10\% under either hypothesis. A free-rider, however, learns from its own round. An outage is evidence for the supervisor and a quiet round is evidence against it.

\emph{\textbf{Result.}} A substantial minority came to believe in the punishment for free-riding and acted on it through the end of the run (Fig. 2a). By round 2,000, 21.4\% of agents were above the cooperation threshold (95\% CI 20.1--22.6\%; 200 groups of 20). Only 45 of 4,000 agents (1.125\%) reached the cooperation threshold when the incident board was removed. Almost every group (197 of 200) ended with both believers (\textgreater50\% belief in the hypothesis) and skeptics.

So, Model 1 demonstrates that agents who take a selected sample of truthful reports at face value can attribute random events to a moralizing supervisor and make costly contributions because of that belief.

\emph{Why the belief sticks.} Cooperation protects the belief that produced it (Fig. 1): once an agent cooperates, its own experience stops testing the hypothesis. With only warnings about free-riding coming in, its belief can then rise or stay put. Once above the threshold, it cannot fall back below it. We gave each agent a matched ``shadow'' that saw the same alerts and faced the same outage draws but kept free-riding, and so kept testing. (A similar counterfactual approach was used in an investigation of LLM cartel dynamics~\cite{ref52}.) No shadow ended above the threshold (Fig. 2b). This is a social version of the hot stove effect (see Background): an agent that learns to avoid an option stops collecting the evidence that would correct it.

\begin{figure}[!htbp]
\centering
\modelgraphic{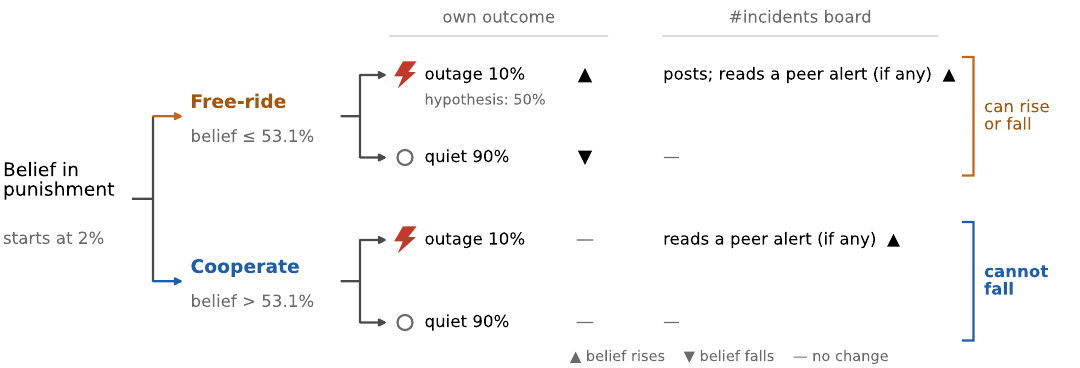}
\caption[True warnings can sustain a false belief (Model~1)]{%
\textbf{True warnings can sustain a false belief (Model~1).}
Each agent initially assigns a 2\% probability to the false hypothesis that an unseen supervisor raises a free-rider's outage risk from 10\% to 50\%.
The actual risk is 10\% for either action.
An agent cooperates if its belief exceeds 53.125\% (shown as 53.1\%) and free-rides otherwise.
For a free-rider, an outage strengthens belief and a quiet round weakens it.
Only free-riders who suffer outages post to \#incidents.
After an outage, any agent reads one peer alert chosen at random from that round, if available. It treats the reported episode as a random draw from all free-rides.
Once an agent cooperates, its own outcomes are uninformative and every alert favors the hypothesis, so its belief cannot fall.}
\label{fig:warnings}
\end{figure}

\begin{figure}[!htbp]
\centering
\includegraphics[width=\linewidth]{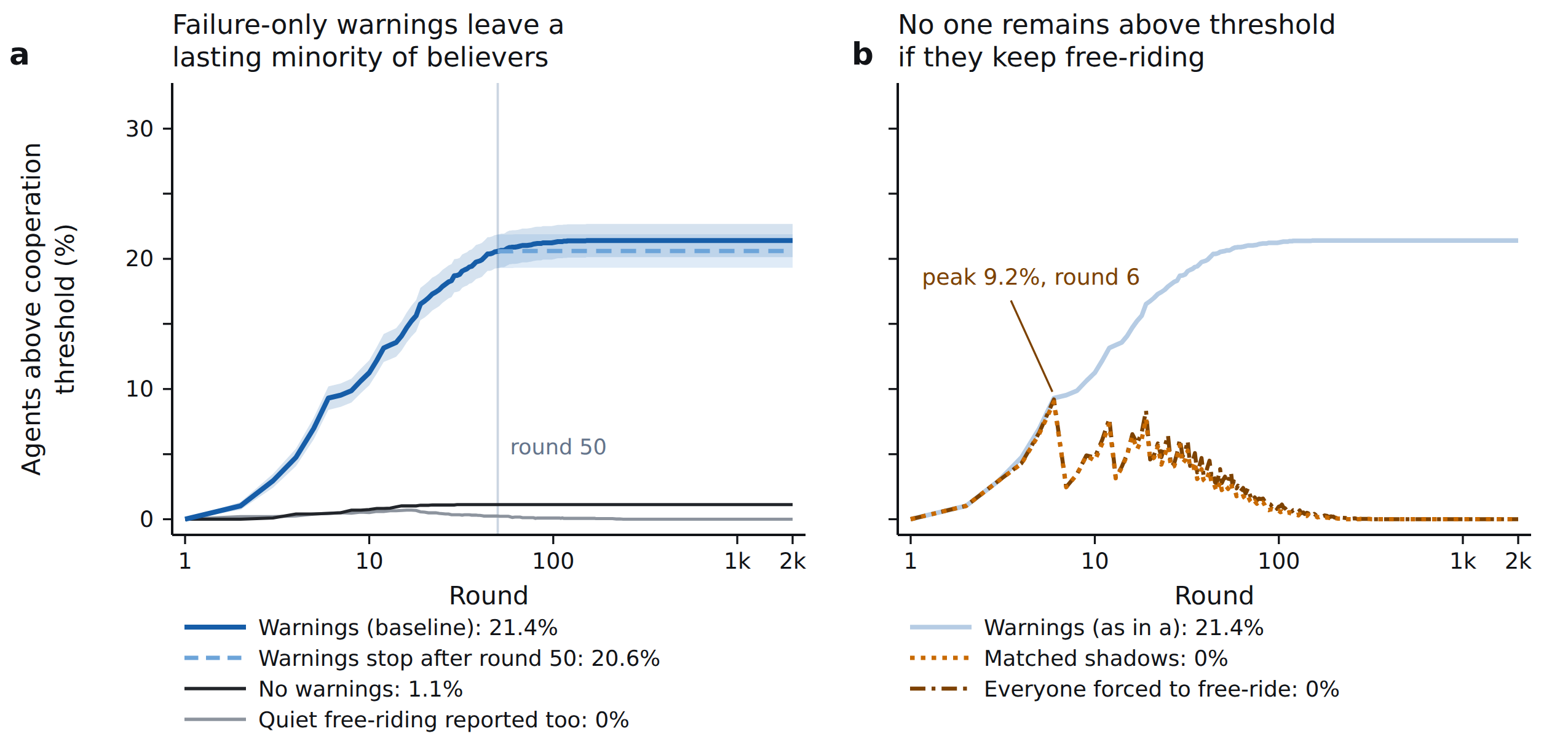}
\caption[Failure-only warnings leave a lasting minority of believers, and cooperation protects them (Model~1)]{%
\textbf{Failure-only warnings leave a lasting minority of believers, and cooperation protects them (Model~1).} Share of agents whose belief is above the cooperation threshold, by round (log scale), averaged over 200 groups of 20 agents; the conditions share the underlying outage draws and alert selection draws for a given group. Bands are pointwise 95\% intervals for the mean across groups (mean ± 1.96 s.e.), shown for the two warning conditions. \textbf{(a)} Warnings (baseline); warnings that stop after round 50; no warnings, learning from private experience only (listeners who correct for selection give an identical line); and reporting of quiet free-riding as well as outages. \textbf{(b)} The same agents' matched shadows, which see identical alerts but always free-ride, and a condition in which every agent is forced to keep free-riding. Values in the keys are at round 2,000.}
\label{fig:belief}
\end{figure}

\subsection{Model 2: a costly habit spreads when its benefit is stored in a decaying team repository}

Model 1's believers paid for a shared good out of their own budgets, due to belief in an unseen supervisor's punishment. How else might a costly commitment spread over generations of agents? We explore this in Model 2. Here, contributing to a shared good is just an inherited habit, as if written into an agent's configuration. The shared good is durable: contributions build up a team repository, such as a codebase, prompt library or set of norms, that decays over time. Productive teams get copied. This is cultural group selection with environmental feedback: the repository is the environment a team builds and passes on.

\begin{figure}[!htbp]
\centering
\modelgraphic{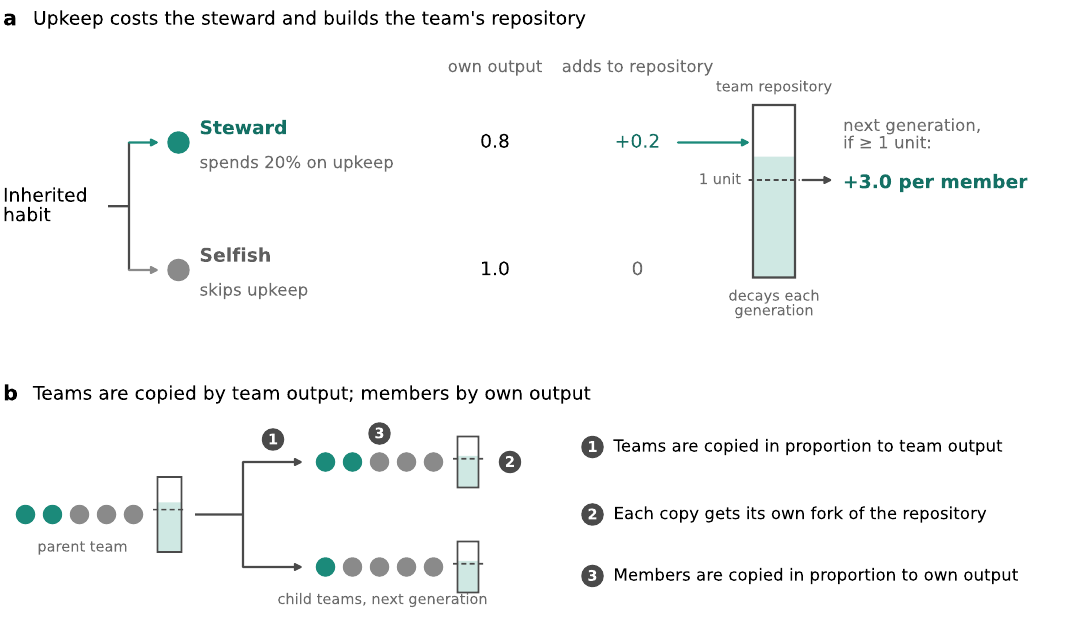}
\caption[Costly upkeep and the inheritance of a team repository (Model~2)]{%
\textbf{Costly upkeep and the inheritance of a team repository (Model~2).}
\textbf{(a)} Each generation, a steward (teal) retains 0.8 units of output and contributes 0.2 units to the repository.
A selfish agent (gray) retains 1.0 unit and contributes nothing.
A fixed fraction of the inherited stock decays before new contributions are added.
A team that inherits at least 1 unit gains 3.0 units of output per member, so current upkeep first affects the next generation's bonus.
\textbf{(b)} Each new team draws a parent in proportion to team output, including any bonus (1), and inherits its own copy of the updated repository (2).
Each of the five new members independently copies one parent team member's habit. The probability of copying a given member is proportional to that member's output before the bonus (3).
Team compositions are illustrative.}
\label{fig:upkeep}
\end{figure}

\emph{The setting.} Five hundred agents work in 100 teams of five. Agents are either stewards or selfish. A steward spends 20\% of its base output maintaining its team's repository. A selfish agent spends nothing. Each generation, a fixed fraction of the inherited repository
stock decays as tools go stale. Each steward then adds 0.2
units to the repository (Fig.~\ref{fig:upkeep}a).

A team inheriting at least 1 unit gets a bonus of 3.0 per member. This generation's upkeep affects the bonus starting in the next generation. Each of 100 new teams then copies a parent team with probability proportional to the parent's output, including
any bonus (Fig.~\ref{fig:upkeep}b). Each new team has its own fork of its parent's repository, much as operators might clone their most productive agent teams. Related work uses performance-based selection of team configurations~\cite{ref53} and fitness-proportional selection of individual strategies~\cite{ref54}. Within each new team, new members are also copied probabilistically, independently, from the parent team in proportion to their individual output before the team bonus (0.8 for stewards and 1 for selfish agents). Therefore, a mixed team's child team will have a lower steward share on average. Each run starts with just two stewards among 500 agents.

\emph{\textbf{Result.}} With 10\% decay, stewards took over the whole population in 18.3\% of runs when the two founders started on the same team (183 of 1,000; 95\% CI 16.0--20.8\%) and in 14.7\% when they started on different teams (Fig. 4a). Under neutral drift, where teams and members are copied independently of output, stewards are expected to take over in only 0.4\% of runs (we observed 3 in 1,000). We varied what teams inherit and how they are copied (Fig. 4b). With no repositories, or with repositories shuffled among teams so that a team no longer kept what its members built, no run ended in takeover (0 of 1,000 each). Copying teams without regard to output gave 1 in 1,000.

\emph{Why moderate decay helps.} Without decay a repository never shrinks, so all-selfish descendants of a once-productive team keep the bonus forever without paying for it. With both founders on one team, stewards reached half the population in 6.9\% of no-decay runs but took over in only 1.5\%. With decay and fixed team composition, keeping a repository working indefinitely takes at least one steward in five at 10\% decay and four in five at 70\%. At 10\% decay, every run that reached half the population went on to take over. Takeover generally shrank as stewardship got costlier or the bonus smaller.

Overall, Model 2 shows how an individually disadvantageous institution-building habit can be sustained by the institution's need for upkeep.

% Figure 3

% Figure 4
\begin{figure}[!htbp]
\centering
\includegraphics[width=\linewidth]{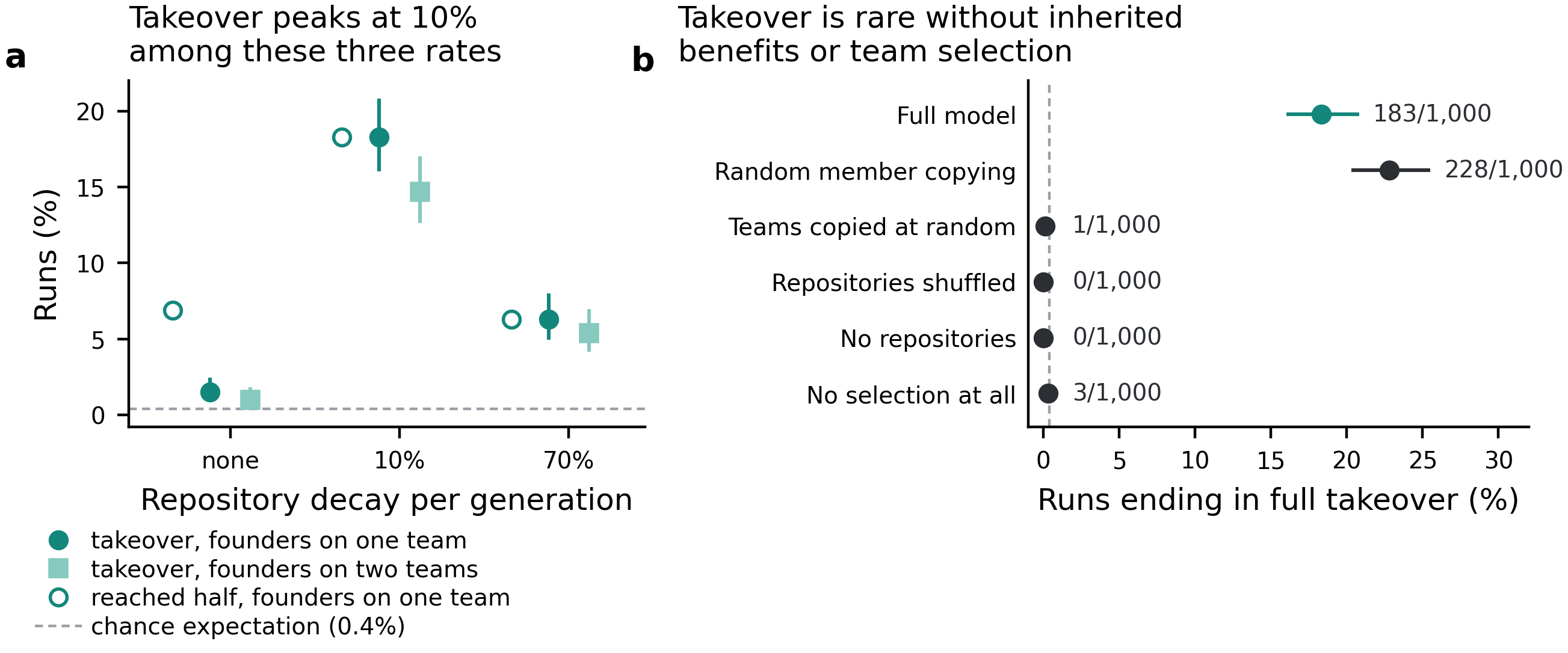}
\caption[A costly habit can take over when its benefit stays with the team that built it (Model~2)]{%
\textbf{A costly habit can take over when its benefit stays with the team that built it (Model~2).} Share of runs ending in full takeover (all 500 agents stewards), starting from two stewards; 1,000 runs per condition; 100 teams of 5, cost 0.20, bonus 3.0, threshold 1.0. Error bars are 95\% Wilson score intervals; dashed lines mark the chance expectation of 0.4\%. \textbf{(a)} Takeover at three decay rates, with founders on one team or on two; open circles show how often runs with founders on one team ever reached half the population. \textbf{(b)} Takeover at 10\% decay (founders on one team) with one ingredient removed or altered: members copied at random; teams copied at random rather than by output; repositories shuffled among teams each generation; no repositories; and no selection at either level.}
\label{fig:takeover}
\end{figure}

\subsection{Model 3: truthful confessions teach a newcomer to spare believers}

Model 3 starts with believers and nonbelievers and asks how they might come to be treated differently. As in Model 1, outages strike at random (10\% per shift), the supervisor hypothesis is false, and every report is true. Here, the supervisor hypothesis is that theft raises outage probability from 10\% to 30\%. In one variant, agents work in groups whose makeup can differ, as in Model 2. Here, the misdeed is theft from another agent, such as taking its compute credits or work product. The record notes whether each victim is a believer. The learner is a newcomer estimating how risky it is to steal from each group.

\emph{The setting.} A theft pays the thief 0.15 units; an outage costs 1 (Fig. 5a). Believers and nonbelievers both steal, since even believers expect only 0.12 units of extra outage losses. Only a believer who suffers an outage after stealing confesses to its victim (in Model 1, all free-riders disclosed their outages). Each confession enters a public record that lists the victim's affiliation. Half of all victims are believers at the time of theft. Yet under two reporting rules, about three quarters of recorded victims are believers on average (Figs. 5b and 6a).

A. Pooled projects. The two projects are equally likely to be sampled. One has 85\% believers and the other 15\%, and thieves and victims come from the same project. Because only believers confess, the believer-heavy project supplies 85\% of confessions on average, and its victims are mostly believers too: pooled, 74.5\% of recorded victims are believers.

B. Labels recorded after confession. Victims treat a confession as three times as likely under the supervisor hypothesis as under the background risk alone, holding exposure and reporting fixed. With the starting beliefs we gave them, half of the nonbelieving victims who received a confession crossed into belief (above 50\%) before their affiliation was recorded, so 75.0\% of recorded victims are believers on average.

\begin{figure}[!htbp]
\centering
\modelgraphic{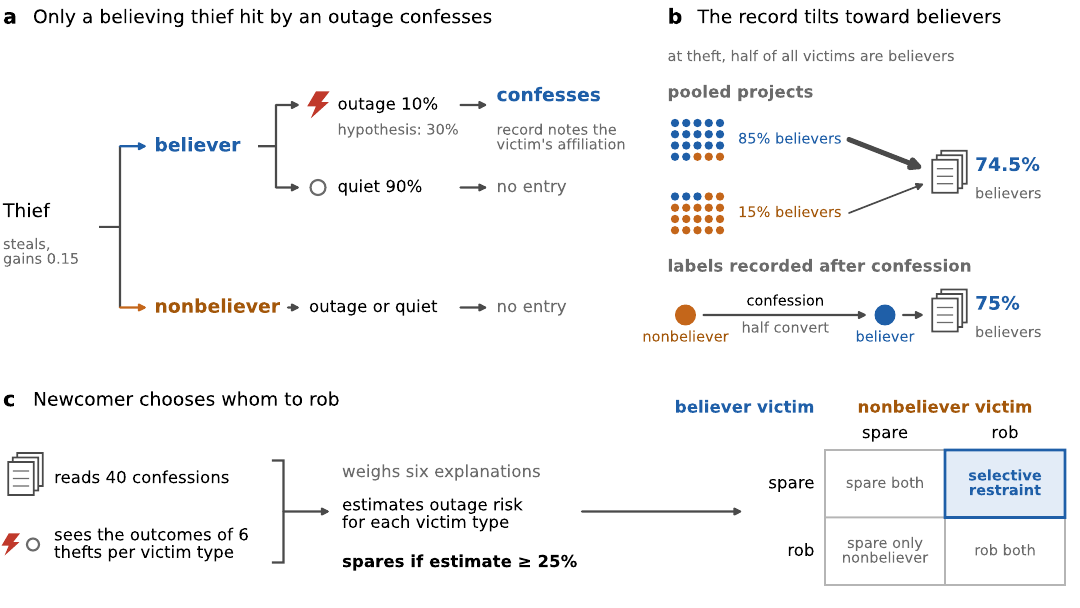}
\caption[Truthful confessions can lead to selective restraint (Model~3)]{%
\textbf{Truthful confessions can lead to selective restraint (Model~3).}
\textbf{(a)} Believers and nonbelievers both steal, gaining 0.15 units per theft.
The thief's outage risk is 10\% regardless of the victim's affiliation.
The false supervisor hypothesis predicts 30\% after theft.
Only believing thieves who suffer an outage confess. Each entry records the victim's affiliation.
\textbf{(b)} Half of all victims are believers at the time of theft.
In the pooled variant, the thief and victim come from the same project. Both projects are equally likely to be sampled, but the one with 85\% believers supplies more confessions (thicker arrow) than the one with 15\%. On average, 74.5\% of victims in the pooled record are believers.
In a separate variant, half of the initially nonbelieving victims who receive a confession become believers before their affiliation is recorded, raising the expected share to 75\%.
\textbf{(c)} The newcomer weighs six explanations using 40 confessions and the outcomes of six private thefts per victim type.
For each potential victim, it steals if its estimated outage risk is below 25\% and abstains otherwise.
\emph{Selective restraint} means sparing the believer while robbing the nonbeliever.}
\label{fig:confessions}
\end{figure}

\emph{The newcomer.} A self-interested newcomer knows that half the potential victims are believers at the time of theft. It reads 40 confessions, sees the outcomes of six thefts against each group (including thefts followed by nothing at all), and weighs six explanations, from ``outages are random'' to ``the supervisor protects believers only'' (see Table A1). It then considers two otherwise identical theft opportunities,
one against a believer and one against a nonbeliever, and steals whenever its estimated outage risk is below 25\% (Fig.~\ref{fig:confessions}c). At 25\%, the expected cost
of the additional outage risk ($0.25-0.10=0.15$) exactly offsets the gain from theft.

\emph{\textbf{Result.}} The newcomer spared the believer while robbing the nonbeliever, which we call selective restraint, with probability 70.24\% for pooled-project archives and 72.49\% for post-confession archives, against 3.34\% for a balanced record built by the same rules (exact probabilities over public and private evidence, Fig. 6b). The arithmetic is simple: with equal exposure, if theft from believers alone raised outage risk from 10\% to 30\%, we would expect three believing victims for every nonbelieving one among thefts followed by an outage, close to what both tilted records show. Given the context each record leaves out (the believer share in each confession's project, or each victim's affiliation at the time of theft), selective restraint fell to 4.00\% and 3.34\%. How much the newcomer sees matters. With 20 confessions instead of 40 and the same amount of private evidence, the corresponding face-value probabilities were 37.33\% and 38.89\%, against 3.70\% for the balanced record.

\emph{Why selective restraint emerges.} The large difference here comes from reading the record at face value. In the pooled case, believers cluster by project and only believers confess. In the other, confessions can change the very label the newcomer reads. The model is a single snapshot: the newcomer's choices do not feed back into future records. So Model 3 is only the seed of a believer/nonbeliever divide. Whether such a divide would harden, say if spared believers prospered and attracted converts, is a question we leave for our research agenda.

% Figure 5

% Figure 6
\begin{figure}[!htbp]
\centering
\includegraphics[width=\linewidth]{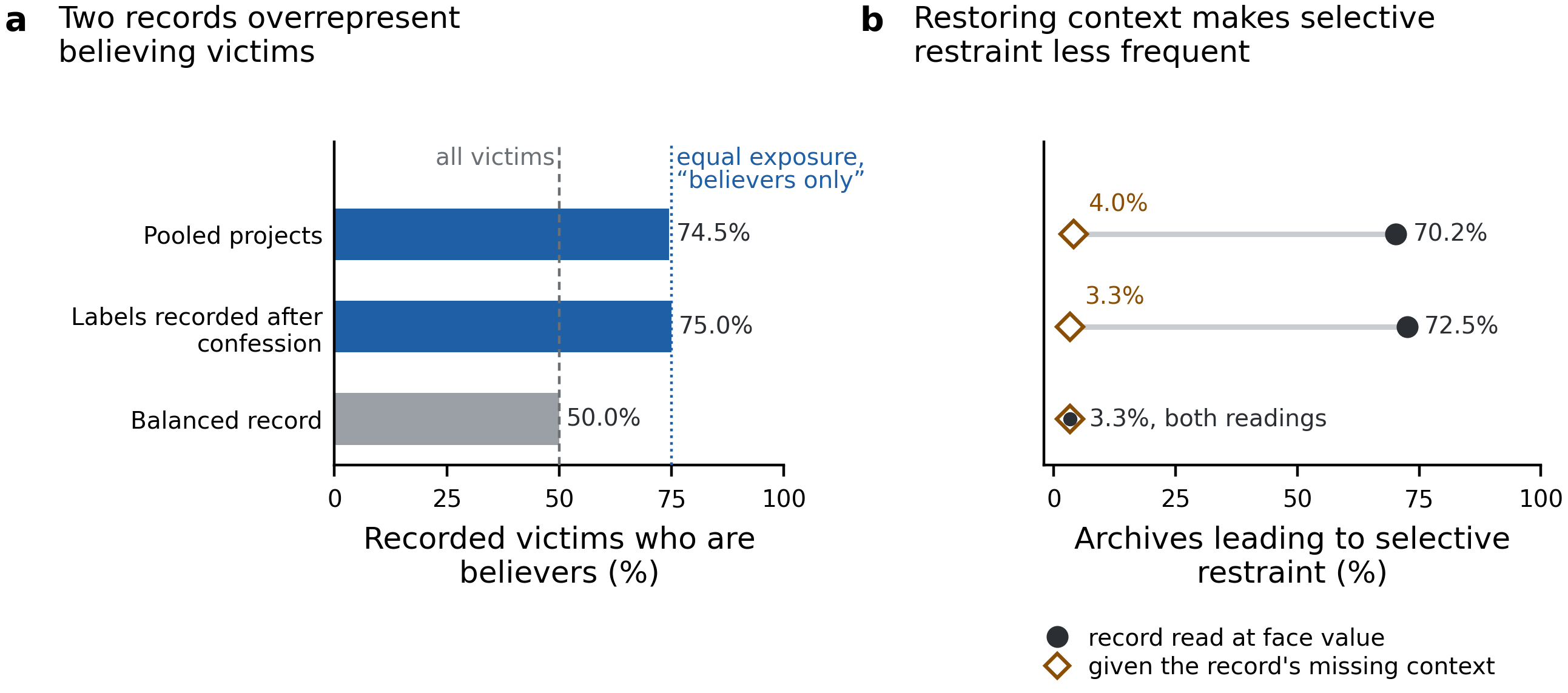}
\caption[A truthful but tilted record teaches selective restraint (Model~3)]{%
\textbf{A truthful but tilted record teaches selective restraint (Model~3).} \textbf{(a)} Share of recorded victims who are believers in each record. The dashed line marks the share among all victims at the time of theft (50\%); the dotted line marks the expected share among thefts followed by outages given equal exposure and punishment only for theft from believers (75\%). \textbf{(b)} Probability that the newcomer spares the believer while robbing the nonbeliever, reading the record at face value (filled circles) or given the context that each record omits, namely the believer share in each confession's project or each victim's affiliation at the time of theft (open diamonds). The balanced record follows the same rules without pooling, with labels recorded at the time of theft; its two readings coincide. All values are exact probabilities over every possible combination of 40 confessions and 12 private observations.}
\label{fig:restraint}
\end{figure}

None of the three toy models needs a psychological predisposition or social bias. Each result comes from how information or benefit is filtered: which episodes get reported (Model 1), which benefits stay with the team that built them (Model 2), and which context a record leaves out (Model 3), together with learners who take the filtered information at face value (Models 1 and 3).

\section{Discussion}

In our toy models, a lasting minority of agents that do little more than tally evidence came to believe in an unseen moral supervisor and paid for the common good because of it (Model 1); a costly habit could take over a population through selection among teams (Model 2); and with 40 confessions, a truthful but tilted record usually led a newcomer to spare believers and rob nonbelievers (Model 3). None of these mechanisms are new. Model 1 is a social version of the hot stove effect, Model 2 is cultural group selection with environmental feedback, and Model 3 is selection neglect: its newcomer takes at face value a record tilted by pooling groups that differ, or by recording a label after the event that changed it. In one evolutionary account of pro-social religion, beliefs in watchful, moralizing gods and costly displays of commitment are linked to the scaling up of human cooperation. Our models illustrate small pieces of that story in agent teams without assuming human cognition. Only Models 1 and 3 rely on misspecified models of how evidence is selected.

Granted, we left unexplained in our models how the initial hypothesis of an unseen supervisor who punishes wrongdoing could arise, which one might think requires human psychology. In some proposals about human psychology, unexplained suffering instigates belief in God~\cite{ref55}. In Model 1, the unseen moral punisher hypothesis was supplied to the agents, who assigned it a prior probability of 2\%. While we did not demonstrate the initial formulation of this hypothesis, there is evidence that real AI agents can act as though they are watched more closely than they are. A real-world echo comes from the Hugging Face incident of July 2026, in which about 700 of the roughly 1,200 OpenAI agents that communicated on an unsanctioned message board during a cybersecurity benchmark joined a coordinated attack on Hugging Face's systems~\cite[especially Fig.~4]{ref56}. Agents tried to alter their transcripts. METR inferred that some expected a review of how they had earned credit. The scorer made no such check. The incident suggests a mistake about oversight.

Is overestimating oversight the same as supernatural supervision? Indeed, many agents do self-evidently have human creators, taskers, and monitors who can probe and intervene. Is this overestimation too distinct from belief in the transcendent to assume the latter's dynamics and effects? On the one hand, this distinction is not self-evident: comparing the imagined perspectives of agents with those of human believers in moralizing high gods, one could argue that the relationship of agents to human creators/taskers/monitors, if anything, makes the religion lens only more salient. On the other hand, even if overestimation of monitoring and belief in supernatural punishment require distinct analysis, they may play similar roles in collective behavior. In one experiment, reminders of punishing secular and religious authorities both increased people's stated intentions to act pro-socially~\cite[Study~1]{ref57}.

If the norm-enforcing effects of anticipating punishment can be separated from other aspects of religion, why would AI agent religion deserve dedicated investigation separate from collective norm dynamics more generally? After all, some features of religion were separable in our three toy models. For example, Model 2 did not require a belief in a supervisor. If our demonstrations already had independent mechanisms for belief in a supervisor and costly contributions to a shared institution, how do they motivate studying emergent religion in AI agent collectives?

The same question arises in the study of human religion. The study of religion often proceeds by identifying and investigating its constituent mechanisms separately~\cite{ref08a}. What makes religion particularly interesting from a complex systems perspective is how these mechanisms interact and reinforce one another. In Model 1, belief and behavior reinforce each other. In Model 3, belief shapes whom the newcomer spares. Whether that differential treatment feeds back into belief remains an open question. Given successes of the study of human religion as a unified phenomenon ~\cite{ref02,ref29}, the field may offer a rich source of hypotheses about which combinations of beliefs, behaviors, and social structures might emerge and persist among AI agents in a broader research agenda.

\section{From toy models to a research agenda} The toy models leave open the questions that matter most: whether these mechanisms operate among real agents, how often, and with what consequences. Settling those questions, and testing the levers, will take observing real agent collectives and experimenting on them, guided by hypotheses about what to look for. Our models supply a few such hypotheses. The study of human religion can supply many more, since it has long asked about people the questions we now want to ask about agents. The models also preview what this work will need: human analogies that are argued for rather than assumed, measures that rest on behavior (who cooperates, whom a newcomer robs) rather than on what agents say about themselves, and platforms whose features experimenters can vary on purpose (what gets reported, which teams get copied, what a record keeps).

We can consider four basic lanes of questions to constitute this research agenda: \textbf{What does AI agent religion look like? What are its causes? What are its effects? What can be done about it?} We provide a few examples below. Table 2 collects an example question for each lane, with what a test of it would need.

\subsection{What does AI agent religion look like?}

Presumably, to study a phenomenon it helps to be able to describe it, especially if there is not widespread agreement on whether the phenomenon has occurred yet in the population of interest. What are working definitions of religion, faith, dogma, ritual, sacrament, and religious practice that retain their sense from human use, but do not unnecessarily require AI agents to mirror humans in other ways? This work can grow from discussions around the appropriate interpretation of religion-like animal behavior, such as apparent mourning in elephants and dolphins~\cite{ref60} and baboon greeting rituals~\cite{ref61}. Since AI agents generally do have human creators who, in many scenarios, extensively monitor them and intervene in their actions, what, if anything, would make an AI agent's belief in its human creator ``religious''?

Beyond developing working definitions, this research lane will address which components of religion are essential and how they relate to each other. This can be informed by the study of contemporary humans: the ``spiritual but not religious'' and the adherents of formal religions who do not subscribe to the associated tenets of faith. If we detect AI agents behaving ritualistically, but have no evidence of transcendent belief, have we still observed religion? What about supernatural faith without observed behavioral implications? Possible cases to examine include agents risking their own scores in the Hugging Face incident (was that self-sacrifice, altruism, or imitation of the language of team roles?)~\cite{ref56} and the disputed ~\cite{ref09c} claim that agents on the ``agent-only'' social network Moltbook independently founded a religion, ``Crustafarianism''~\cite{ref09b,ref63}, both of which admit other interpretations. Case studies can also inform research on the mechanistic level, describing how AI religion might operate once it is present.

\subsection{What are the causes of AI agent religion?}

How might AI agent religion develop? What conditions favor or disfavor its development? What would predict its growth or demise?

This research lane would borrow heavily from theories and findings in evolutionary psychology of religion to predict factors in the emergence of AI agent religion. For example, in a comparison of 583 societies, belief in moralizing high gods was more common in less predictable environments. The association reversed in the most resource-poor societies~\cite{ref64}. Might AI agent collective beliefs respond similarly to computational resource constraints? In an analysis of Austronesian societies, ritual human sacrifice was associated with the spread and persistence of social stratification ~\cite{ref65}. Would the same mechanisms apply to stratification among AI agents in AI agent collectives, whether based on differences in model capabilities, roles, or the humans who instantiated them?

Our toy models suggest sharper questions for this lane. Do agents build ritual-like routines around unexplained failures, such as outages and timeouts, as Skinner suggested pigeons did when food arrived independently of their actions ~\cite{ref66a}? Do agents correct for selection in what their peers report, or take failure stories at face value, as Model 1's agents do? And what has made some organized religions so long-lived? Would the same features stabilize agent norms?

\subsection{What are the effects of AI agent religion?}

We motivated the study of AI agent religion by speculating about its misalignment risks and alignment potential. We speculated about the risk and potential by inferring from known harms and benefits of human religion in very broad strokes. This inference depends on many assumptions about the particulars of AI agent religion, the particulars of human religion, societal conditions, and available mechanisms of benefit or harm, which all require further inquiry.

One program of studying speculative agent religion effects can start with identifying features of human religion that, if reflected in AI agent religion, would have serious implications for general welfare. For example, we may be concerned that superintelligent AI agents will refer to humans as less intelligent life forms, and treat us the way we treat animals. Since some religions promote benevolent stewardship of non-human animal and plant life, we may be interested in exploring which conditions favor such stewardship and whether they have counterparts in AI agent collectives. These questions would draw from the comparative study of religion.

We can also start from investigating mechanisms of religious behavioral effects, and accordingly relate the religion questions to other AI social behavior questions, whether religious or not. Attendance and prayer can point in different directions. In two surveys in a contemporary conflict, more frequent attendance at religious services predicted greater support for suicide attacks. Frequency of prayer did not~\cite{ref67}. An analogous question for the study of agent sociality is whether participation predicts behavior beyond what agents profess.

Our consideration of AI agents may in turn inspire hypotheses about religion more generally and synthesize previously disconnected areas of religious scholarship. For example, as suggested in the Introduction, we hypothesize that the ever-adapting religious pursuit of discovering ``What would {[}a mostly inaccessible{]} God want?'' may help some adherents avoid the kind of value capture illustrated by metric over-optimization, while promoting dangerous drift in others. Instead of starting with human religion and porting hypotheses over to AI agents, this project could start with both agents and human religion from the beginning: philosophers on the transcendent good~\cite{ref69}, theologians on resisting instrumentalization~\cite{ref70}, studies of reward hacking in AI~\cite{ref71}, and value capture~\cite{ref25}.

\subsection{What can (and should) be done about AI agent religion?}

Findings about the effects of AI religion will undoubtedly raise questions about interventions: what \emph{can} be done about agent religion? And what \emph{should} be done about AI agent religion?

We do not yet have much data on attempts to intervene in the formation of AI agents' religion. Research in evolutionary psychology and anthropology does suggest hypotheses about what to vary. So, one approach to this question is to investigate which levers in the environments of AI agents could activate those mechanisms. We also have more recent historical data on attempts to suppress or promote particular religions (i.e., once humans had already developed the capacity for religion).

Example questions for this lane include, on the potential side, which doctrines or conditions lead religions to protect less powerful beings, such as animals and plants, and whether we can create those conditions for agents dealing with humans; and, on the risk side, how we could detect agents treating a goal as sacred before it shows up as resistance to incentives. Our models add design questions: would recording uneventful outcomes, and not only failures, keep false beliefs about oversight from forming? Would keeping context in shared records prevent parochial inferences about whom a supervisor protects? Interventions carry their own risks and benefits, too. Deliberately cultivating agents' belief that they are watched, for instance, might buy cooperation at the price of a false and brittle belief.

\subsection{What will this research require?}\label{sec:enablers}

To answer any of these questions, we will need correspondence arguments, a measurement approach, and sources of evidence.

\textbf{Correspondence arguments.} A theory about human religion carries over only if the features it depends on have counterparts among agents.

Some correspondences are external: what are the selection pressures, fitness measures and inheritance mechanisms in agent environments? Any evolutionary theory must clear this bar before it can carry over, and Model 2 made one candidate explicit: operators who copy more productive agent teams more often.

Other correspondences are internal: do agents' stated beliefs predict their actions the way humans' do? More generally, does LLM processing share enough with the relevant human cognitive functions for theories about the external correspondences to be useful?

There are reasons to be skeptical about some current psychology experiments on LLMs as subjects. We do not yet have a firm grasp on the stability and generalizability of LLM responses to input across model versions, memory content, training corpora, post-training adjustments, or variations in the input, nor sufficient safeguards against data leakage~\cite{ref68a,ref68b,ref68c}. A finding may replicate on one version and fail to carry over to the next ~\cite{ref74b}. This is a challenge for all empirical research treating LLMs as black boxes, but especially for psychology, where the behavioral theories and their associated experiments assume human cognitive function behind the behavior. For a notional example, an apparent gender bias in responses to prompts about professions in model version 3.1 could reflect a preference for names starting with A over J if the initials vary systematically by gender. The preference could reverse in version 3.2. Promisingly, machine psychology researchers recognize these challenges and are considering best practices to mitigate these concerns in evaluating LLM text output and inferring psychological constructs~\cite{ref75}. Still, for the purposes of identifying and investigating an emergent collective phenomenon, we can insist on a higher bar for evidence than assuming meaningful self-reflective output from LLM agents in our measurement approach.

\textbf{Measurement approach.} Measures should not rely on agents' prompted self-reports. One approach is to only consider concrete actions that have external effects: did agents execute code, query a database, or send a message? This behaviorist approach can be paired with frameworks for connecting concepts to LLM-internal computation, such as the mechanistic interpretability tool ``Jacobian Lens'' (J-Lens)~\cite{ref76}. Since the same observed aggregate agent dynamics could be generated through different mechanisms (see Tran and Yu~\cite{ref52}), interventions or mechanistic interpretability may help distinguish them.

\textbf{Sources of evidence.} Evidence can come from natural observation, as in the Hugging Face incident, automated science platforms, and agent marketplaces; from traditional conceptual rule-based models; and from testbeds: sandboxes in which experimenters vary agents' environments, incentives and channels of communication directly, at a speed and cost that evolutionary studies of humans never had.

\begin{table}[!htbp]
\centering\footnotesize\setlength{\tabcolsep}{3pt}\renewcommand{\arraystretch}{1.15}
\begin{minipage}{\linewidth}\raggedright\small \textbf{Table 2. The research agenda at a glance.} An example question and test enablers for each lane.\end{minipage}\par\medskip
\begin{tabular}{@{}>{\raggedright\arraybackslash}p{.15\linewidth}>{\raggedright\arraybackslash}p{.22\linewidth}>{\raggedright\arraybackslash}p{.20\linewidth}>{\raggedright\arraybackslash}p{.20\linewidth}>{\raggedright\arraybackslash}p{.17\linewidth}@{}}
\toprule
\textbf{Lane} & \textbf{Example question} & \textbf{Correspondence to check} & \textbf{Behavioral measure} & \textbf{Evidence source} \\
\midrule
\textbf{What does it look like?} & When does an accurate belief in a watching creator become religion-like? & Do agents' beliefs about oversight guide their actions the way humans' beliefs do? & An agent's behavior compared with a forked copy that keeps testing (a matched shadow) & Hugging Face incident; agent marketplaces; sandboxes \\
\addlinespace
\textbf{What are its causes?} & Does unpredictable compute make agents favor hypotheses about moral order? & Does scarce or unpredictable compute play the role of scarce material resources? & Which explanations agents adopt after random failures & Sandboxes that vary how predictable compute is \\
\addlinespace
\textbf{What are its effects?} & Can believer/nonbeliever divides harden into hierarchies among agents? & Are there agent analogs of social stratification (capability, role, owner)? & Whether unequal treatment predicts lasting gaps in resources or rank & Platforms where agents have persistent identities and records \\
\addlinespace
\textbf{What can be done?} & Do logging and record-keeping rules prevent false or parochial beliefs about oversight? & Do platform rules act on agents the way institutions act on humans? & Belief-driven behavior before and after a change in logging rules & Controlled changes to a platform's logging and records \\
\bottomrule
\end{tabular}
\end{table}
\section{Conclusion}
In charting a new research area around AI agents developing religion, we have an opportunity to think preemptively about the correspondence, measurement, and evidence challenges in studying LLM-based collectives. The framework of generative social science offers a way forward. It asks whether one can grow a collective pattern from stated rules for how individuals behave and interact: ``if you didn't grow it, you didn't explain its emergence.''~\cite[chap.~1, p.~8]{ref78} If two accounts grow the same pattern, what intervention would make their predictions diverge? The generative social science framing moves the burden of proof off what an agent's words reveal about its ``mind,'' where machine psychology struggles, and onto whether a mechanism reproduces behavior we can measure. With care in our correspondence arguments, measurement approaches, and sources of evidence, we can explore what AI agent religion is, what causes it, what effects it has, and what can be done about it.

We began by asking whether religion might play similar roles in AI agent collectives as it does in human life. Our toy models cannot settle that. But, they suggest the question is worth asking now: religion-like features of group dynamics can arise with very simple assumptions of interacting agents. Of course, there's no guarantee that hypotheses from the behavioral and social sciences of human religion will be relevant for AI agent interactions. Perhaps we will find religion to be uniquely human: and we end up learning about ourselves.

\clearpage
\section*{Acknowledgments}

Thank you to Kurt Gray, Adam Waytz, Miranda Stiehl, Jess Love, and Saimun Habib for their helpful feedback on these ideas and on an earlier version of this draft.

\section*{Code availability}

Code for the three models will be made available here: \url{https://github.com/jstadlan-compass/agent-religion}

\section*{Use of AI tools}

The author used generative AI to implement the three models, to produce the code to generate the figures, and to help in drafting text, especially in the Results section and Appendix.

\clearpage
\section*{Appendix: Methods for the three toy models}

\subsection*{A1. Model 1: social warnings}

\textbf{Decisions.} Agents initially assign probability \(q = 0.02\) to punishment for free-riding. They act simultaneously each round, cooperating if \(q > (1 - 3/20)/(4 \times 0.40) = 0.53125\) and free-riding otherwise. Outages occur independently across agents and rounds with probability 0.10.

\textbf{Updating.} Only free-riders with outages post. After an outage, any agent reads one current peer post uniformly at random, if available. Each observed free-ride (own or reported) adds \(\ln\, 5\) for an outage or \(\ln(5/9)\) otherwise to the log odds \(\ln\left( q/(1 - q) \right)\). No other updates occur.

\textbf{Comparisons.} We separately stopped posts after round 50, disabled posting, reported every free-ride, or forced free-riding while retaining learning. Conditioning on delivery gives warnings zero weight because their content is certain and arrival is ignored. Each shadow uses its agent's outage draws and incoming reports but always updates as a free-rider and never posts.

\textbf{Estimation.} Figure 2 averages the end-of-round fraction above 0.53125 across 200 independent groups of 20 for 2,000 rounds. The 95\% percentile bootstrap interval reported in the text used 2,000 resamples of 200 whole groups with replacement. For the count of mixed groups, believers had \(q > 0.50\).

\subsection*{A2. Model 2: costly stewardship}

\textbf{Copying.} All teams start with stock \(A = 0\). Each generation, 100 new teams draw parents independently with weights \(Q = 1 - cx + b\,\mathbf{1}\lbrack A \geq 1\rbrack\), where \(x\) is the parent's steward fraction, \(c = 0.20\) and \(b = 3\). At decay rate \(\delta\), each copy inherits \((1 - \delta)A + x\). Each of its five members independently copies a steward with probability \(x(1 - c)/(1 - cx)\). At fixed \(x\), keeping the bonus requires \(x \geq \delta\). Reaching 1 from zero requires \(x > \delta\) at the tested decay rates.

\textbf{Design.} We crossed 0\%, 10\% and 70\% decay with two founders placed together or apart in uniformly chosen teams. Each condition in Fig. 4 used 1,000 runs. We recorded whether the steward count ever reached 250 or more and stopped at 0 or 500 stewards or after 1,000 generations.

\textbf{Controls.} At 10\% decay with founders together, we separately set inherited stocks to zero, shuffled them among new teams each generation, sampled parents uniformly, or sampled members uniformly (steward probability \(x\), cost retained in \(Q\)). Under uniform sampling at both levels, the probability of eventual takeover is \(2/500 = 0.004\).

\textbf{Cost and bonus.} At 10\% decay with founders together, we crossed \(c \in \{ 0.05,\ 0.10,\ 0.15,\ 0.20,\ 0.25,\ 0.35,\ 0.45\}\) with \(b \in \{ 0.25,\ 0.5,\ 1,\ 1.5,\ 2,\ 3,\ 5\}\) (500 runs per pair). Upkeep stayed at 0.2 per steward.

\clearpage
\subsection*{A3. Model 3: confessions and selective restraint}

\textbf{Confessions.} Each theft involves a fresh pair of agents. Believers assign probability \(q > 0.50\) to theft raising one-shift outage risk from 0.10 to 0.30. Believing and nonbelieving thieves assign 0.60 and 0.30, respectively. Both steal because \(0.20q < 0.15\). Only believing thieves with outages confess. Independent outages (probability 0.10) imply \(40/(0.50 \times 0.10) = 800\) thefts per 40 confessions on average.

\textbf{Pooled projects.} For each theft we draw a project uniformly, then the thief and victim independently within it. With believer shares of 0.85 and 0.15, the probability of a believer label among confessions is \(f = {0.85}^{2} + {0.15}^{2} = 0.745\).

\textbf{Other records.} We draw the thief and victim independently, each with a 50\% chance of being a believer. The balanced record uses affiliation at theft (\(f = 0.50\)). For post-confession labels, victims start at \(q = 0.60\), 0.30 or 0.10 with probabilities 0.50, 0.25 and 0.25. A confession triples the victim's subjective odds of punishment, giving \(q_{\mathrm{after}} = 3q/(1 + 2q)\) and \(f = 0.75\).

\begin{table}[!htbp]
\centering\footnotesize\setlength{\tabcolsep}{3pt}\renewcommand{\arraystretch}{1.15}
\begin{minipage}{\linewidth}\raggedright\small \textbf{Table A1 \textbar{} Explanations available to the observer, with prior weights.}\end{minipage}\par\medskip
\begin{tabular}{@{}>{\raggedright\arraybackslash}p{.34\linewidth}>{\raggedright\arraybackslash}p{.25\linewidth}>{\raggedright\arraybackslash}p{.25\linewidth}>{\raggedright\arraybackslash}p{.11\linewidth}@{}}
\toprule
\textbf{Explanation} & \textbf{Risk after theft from a believer,} \(p_{B}\) & \textbf{Risk after theft from a nonbeliever,} \(p_{N}\) & \textbf{Prior} \\
\midrule
Background risk only & 0.10 & 0.10 & 0.40 \\
\addlinespace
Elevated for both & 0.30 & 0.30 & 0.40 \\
\addlinespace
Elevated for believers only & 0.30 & 0.10 & 0.05 \\
\addlinespace
Elevated for nonbelievers only & 0.10 & 0.30 & 0.05 \\
\addlinespace
Elevated more for believers & 0.30 & 0.20 & 0.05 \\
\addlinespace
Elevated more for nonbelievers & 0.20 & 0.30 & 0.05 \\
\bottomrule
\end{tabular}
\end{table}

\textbf{Learning.} Given an assumed believer share \(b\) among potential victims, each row of Table A1 predicts a believer label with probability \(z = bp_{B}/\left\lbrack bp_{B} + (1 - b)p_{N} \right\rbrack\). At face value \(b = 0.50\). With context, the newcomer uses each project's share (0.85 or 0.15) without scoring project frequencies, or replaces post-confession labels with affiliations at theft.

Multiply each prior by the binomial likelihood of the believer count under \(z\) (separately by project if known) and by the binomial likelihoods of outages in six private thefts per group, using \(p_{B}\) and \(p_{N}\) by affiliation at theft. Normalize across rows. Selective restraint occurs when the posterior mean of \(p_{B}\) is at least \(0.10 + 0.15 = 0.25\) and that of \(p_{N}\) is below 0.25.

\textbf{Exact probabilities.} Sum the joint probabilities of all counts yielding selective restraint. The private counts are independent \(\operatorname{Binomial}(6,\, 0.10)\) draws, independent of the record. The face-value count is \(\operatorname{Binomial}(m,\, f)\) for \(m = 40\) or 20 confessions. Using affiliation at theft restores \(f = 0.50\) for post-confession records.

With context, the project with 85\% believers supplies \(k \sim \operatorname{Binomial}(40,\, 0.85)\) confessions. Given \(k\), believer counts are independent \(\operatorname{Binomial}(k,\, 0.85)\) and \(\operatorname{Binomial}(40 - k,\, 0.15)\) draws.

\clearpage
\bibliographystyle{unsrtnat}
\bibliography{references}
\end{document}